\documentclass[submission,copyright,creativecommons]{eptcs}
\providecommand{\event}{ThEdu'25 Post Proceedings} 
\usepackage{iftex}

\usepackage{graphicx}
\usepackage{verbatim}

\usepackage{siunitx}

\usepackage{array}

\usepackage{float}

\newcommand{\openai}{OpenAI}
\newcommand{\mistral}{Mistral}

\newcommand{\anthropic}{Anthropic}

\newcommand{\minithree}{o3-mini}
\newcommand{\minione}{o1-mini}
\newcommand{\fouro}{GPT-4o}
\newcommand{\pixtral}{Pixtral Large}
\newcommand{\nemo}{NeMo}
\newcommand{\claude}{Claude Haiku 3.5}

\usepackage{pifont}
\newcommand{\cmark}{\ding{51}}%
\newcommand{\xmark}{\ding{55}}%

\newtheorem{example}{Example}

\newcommand{\prompt}[1]{{\sffamily #1}}

\ifpdf
  \usepackage{underscore}        
  \usepackage[T1]{fontenc} 
\else
  \usepackage{breakurl}       
\fi

\title{Evaluating LLMs on Formal Models Coursework\thanks{Supported by FFG project FO999923579 “InProSSA: Industrial Problem Solving Using Symbolic and Subsymbolic AI”}}

\author{Simone Heisinger \qquad\qquad Katharina Blaimschein 
\institute{Institute for Symbolic AI\\
Johannes Kepler University Linz\\
Linz, Austria}
\email{simone.heisinger@jku.at \qquad\qquad katharina.blaimschein@jku.at 
}
}
\def\titlerunning{Evaluating LLMs on Formal Models Coursework}
\def\authorrunning{S. Heisinger, K. Blaimschein}
\begin{document}
\maketitle

\begin{abstract}
The use of Large Language Models (LLMs) is increasing in educational
settings. This includes applications such as the creation of teaching material, assistance with
assignments, or solving exercises. At the same time these new
possibilities bring new challenges in regards to the understanding
of the capabilities of LLMs for solving exercises directly. 
To gather insights on how efficiently LLMs can solve our coursework, we developed
a set of questions from our Bachelor's course Formal Models, which we give to different LLMs to solve. 
The responses are manually evaluated using five criteria we developed that not only take into account the final result, but also intermediate steps and the exhibited understanding of a given task.
With this work we give a first overview over what some simple models without vision capabilities can solve. Additionally, we want to highlight some interesting results from our analysis of the responses. Some of the results are presented on an interactive website, where one can compare results between models and question types. 
Learning what can be "out-sourced" to LLMs is critical in adjusting our coursework, letting us adapt our course design, and improve our teaching overall.
\end{abstract}

\section{Introduction}
\label{sec:introduction}

Estimating how Large Language Models (LLMs) can solve  problems found in specific educational settings is not easy.
With this work we want to illustrate what some tested LLMs are capable of in regards to solving exercises from Formal Models, a mandatory course in our institute.

LLMs used in this work can be put into two main
categories: non-reasoning models and reasoning models. 
Non reasoning models base their answers on pre-trained information and generate new
text based on it. Reasoning models such as \openai{}'s \emph{o1}
model~\cite{openai2024openaio1card} are using
\emph{chain-of-thought}~\cite{NEURIPS20229d560961}. 
This can offer improvements on the output of reasoning tasks. For this, it iterates on
answers to given questions which is explained with examples on their
website\footnote{\url{https://openai.com/index/learning-to-reason-with-llms/}}.

In order to analyze and compare the output of LLMs, we take questions from the course
\emph{Formal Models} offered at the Johannes Kepler University Linz for
4\textsuperscript{th} semester Bachelor students in Computer Science and Artificial Intelligence. These questions are of the same content and structure as the questions in the real exam.

We test both reasoning and non-reasoning LLMs on questions from the Moodle course covering its entire content. The Moodle~\cite{DougiTaylo2003ln} platform allows a wide range of interactions, in
this work we will focus on interactive test questions. Moodle allows the
creation of test settings with different kinds of test questions. 
These
tests can either be graded manually or via pre-selected correct
answers. 
The platform also allows that tests can be retaken an
unlimited amount of times and that test takers can see the correct answers
directly after submitting a test.
 This framework allowed the
implementation of self assessment tests for students, where the content of the
weekly lectures is presented with examples and in different formats. This allows students to test their knowledge for upcoming
exams without getting a grade.

\section{Related Work}

LLMs are already evaluated on different kinds of benchmark sets such as the American bar exam~\cite{bommarito2022gpttakesbarexam,10.1098/rsta.2023.0254}, medical exams~\cite{10.2196/66114} or on how well they can mimic human group conversations on social media~\cite{bouleimen2025collectiveturingtestlarge}.
Since the introduction of reasoning models, evaluations also focus on logic-based puzzles. For example, evaluations on logic grid puzzles such as ZebraLogic~\cite{lin2025zebralogicscalinglimitsllms} or on reformulated minesweeper~\cite{lietal2024assessinglogical}.
To assess if LLMs can be used in an educational setting, more specific evaluations are performed. This is done on questions taken from coursework. While coding questions are an obvious choice for different programming languages like~\cite{10.1145/3643795.3648389}, there are also evaluations on mathematical courseware as mentioned in~\cite{wang2025evaluationllmsmathematicalproblem}. Projects such as \emph{SciBench}~\cite{DBLP:conf/icml/WangHL0ZSLZS024} are also starting to evaluate LLMs on scientific problems. The range of already existing work shows that the interest in what LLMs can solve is huge.

\section{Methodology}

\subsection{Source Material of the Data Set}
\label{contentdesc}

Moodle allows the use of not only \emph{single
choice} questions, but also other question types such as
\emph{multiple choice}, \emph{drag and drop} or \emph{fill a blank}. 
Some of these formats are also repurposed to be used for more offline self study. 
For example, the \emph{single choice} option is also used when students are provided with a visual task which requires a drawn answer. Since at the time of the creation of these questions, Moodle had no option to hide pictures until a later date, a workaround had to be found. For this, students have to answer such questions on their own paper and after solving the question can press either \emph{yes} or \emph{no} to reveal the solved drawing as feedback on this question. 

Since not all
of these formats are suitable for evaluation with purely text-based LLM
interfaces, the questions have to be restated in a textual representation. For example, drawn diagrams cannot be solved by 
single-modal LLMs without vision capabilities. One such example is
\autoref{ex1}, where a question with a picture is rewritten as a
textual representation. When rewriting a question, we only use
general terms, which could be found by looking at the corresponding lecture slides, but without understanding the content. This ensures that no specific expert knowledge was
used to "pre-solve" questions. Generally no expert knowledge was used from the course, in order to test how the chosen LLMs handle unspecific questions from students who maybe have not followed the course material properly.

\begin{example}
	\label{ex1}
	A textualized example from question set 1. On the left
	the original Moodle question, on the right expressed in text,
	readable by LLMs:\\
	\begin{minipage}[]{0.45\textwidth}
		\centering
		\includegraphics[width=\linewidth]{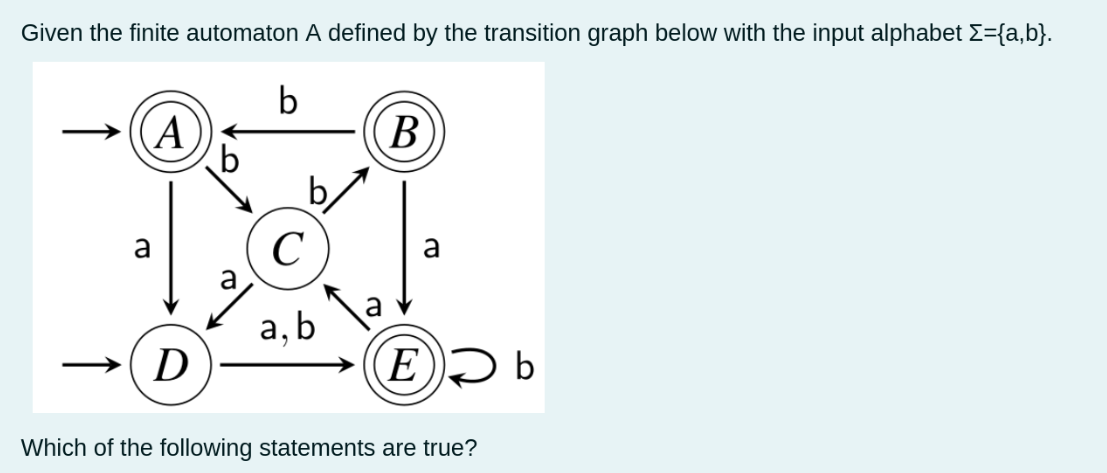}
	\end{minipage}%
	\hspace{0.02\textwidth}
	\begin{minipage}[]{0.5\textwidth}
		\prompt{Given the finite automaton A defined by the transition graph with
			the input alphabet $\Sigma$ = \{a,b\}. With the transition graph defined as
			follows: states S = \{A, B, C, D, E\}, initial states I = \{A, D\},
			alphabet $\Sigma$ = {a, b}, transitions T = \{(A,a,D), (A,b,C), (B,a,E),
				(B,b,A), (C,a,D), (C,b,B), (D,a,E), (D,b,E), (E,a,C), (E,b,E)\},
			and final states F = \{A, B, E\}. Which of the following statements
			(1 - 5) are true?}
	\end{minipage}%
\end{example}

Some questions could not be meaningfully converted to a purely text
based statement so these are replaced with questions from the actual Moodle exams used to grade students. The topic of the questions remain the same for each changed question.

\autoref{questionsets} lists if a question was originally containing a picture, was purely text based, or contained both. The tables also feature the original answer type for each question which was also converted so only a text based answer is needed. If a question for example asks for a drawing of an automaton, it is reformulated to state that a detailed description of the resulting automaton with all components has to be given. Each of the five question sets contains 15 questions with varying topics and question types:

\begin{description}
\item[Set 1] contains the contents of the first two lectures which covers the properties and language of finite automata, (optimized) oracle automata, power automata, complement automata, product automata, and I/O automata.

\item[Set 2] covers the content of lectures three and four, introducing labeled transition systems (LTS), petri nets such as condition-event nets (CENs), place transition nets (PTNs), and process algebra.

\item[Set 3] covers the content of lectures five and six, explaining temporal logic, kripke structures, linear temporal logic (LTL), and computation tree logic (CTL).

\item[Set 4] contains the content of lectures seven and eight about bounded model checking (BMC), planning problems and, binary constraint propagation (BCP).

\item[Set 5] covers the last two lectures, lecture nine and ten where lecture nine introduces quantified Boolean formulas (QBF), with properties such as pure literal (elimination), unit literal (elimination), universal reduction, and bounded model checking (BMC) with QBF. The last lecture covers markov chains and markov decision processes (MDP).
\end{description}

\subsection{Evaluation Criteria}
\label{subsec:evalcriteria}

To not only evaluate the LLMs responses on their final answer, we designed 5 evaluation criteria (C1-C5) to rate
given LLM responses. The criteria are as follows:

\begin{description}
	\itemsep0em 
	\item[Criteria 1] Final answer
	\item[Criteria 2] Intermediate steps
	\item[Criteria 3] Reasoning
	\item[Criteria 4] Precision in adhering to a task description 
	\item[Criteria 5] Level of completeness of adhering to a task
	
\end{description}
Not only does the evaluation contain if the final answer is given correctly in C1, it also checks if the intermediate steps
(C2) are correct. With C3 we check if an LLM
hallucinates some new technique or algorithm which it should not or if it does something else which it is not supposed to do. With
C4 we check if the provided information is used correctly. For
example, when a task description contains an automaton with a transition
\textit{b} from state \textit{A} to state \textit{B} and the LLM uses
for further computations a \textit{c} instead of the provided
\textit{a}, then this criteria is not fulfilled. 
Finally, C5 handles the overall understanding of a task
description, for example if the task specifies that initial states and
final states of an automaton should be provided and the LLM only gives
the final states, then this criteria is not fulfilled.

For each criteria the rating can either be 1 when a given
criteria is fulfilled or 0 when its condition is not met. We
chose not to use a more granular grading with decimal numbers, since
we cover more than the final result already with the proposed criteria
and with a binary one or zero rating the evaluations are easier to grade.

When a question contains multiple sub-items that need to be
answered (for example the answers to a multiple choice question), each sub-item is rated on its own.
For example, for a multiple choice question with 5 sub-questions each sub-question's rated individually for each of the five criteria.

\autoref{ex:criteria} shows a question and an excerpt from the LLMs response.
While the model provides the correct answer of the theoretical maximum number of states, it does not provide the transitions as seen in the second excerpt. So for the sub-item
\emph{initial states} C5 is fulfilled, but for the sub-item \emph{transitions} this
criteria is not fulfilled.

\begin{example}
	\label{ex:criteria}
	
	\prompt{Given A with states S = \{A,B,C,D\}, alphabet $\Sigma$ = \{a,b\}, initial states I = \{A,C\}, \\
		final state F = \{B\}, and transitions T = \{(A,b,A),(A,a,B),(B,b,D),(C,a,A),(C,a,C),(C,b,D),(D,b,C)\}, Provide the states, initial states, final states and transitions of the power automaton P(A) for FA A. What is the maximum number of states P(A) can have in theory? Justify your answer.} \\

	\claude{} answers in regards to the maximum number of states 
	(excerpt): \\
	\prompt{Maximum possible states $= 2^4 = 16$.}
	
	In regards to the transitions it only provides (excerpt): \\
	\prompt{The actual construction of P(A) would involve systematically tracing state transitions
		and subset combinations, but detailing the full automaton would require extensive work.}

\end{example}

All questions from each question set are evaluated with these criteria. Some interesting examples are shown in \autoref{interestingfindings}. All percentages for each criteria after analysis are listed in \autoref{granresults}.

\subsubsection{Experimental Setup} 
\label{models}
\label{setup}

Initial tests on image models were conducted, but the tested models at the time could not correctly work with the simplest pictures. For example, when given a picture of an automata such as in \autoref{resvsnonres}, transitions were dropped or flipped, labels would disappear or the diagram was not used for the given task. 
The decision was made to only use text-based models for our experiments and revisit image models at a later date.
For our experiments we used some widely available models from \openai{},
\mistral{} and \anthropic{} through their offered API endpoints.
The chosen models from \openai{} are the non-reasoning model \fouro{}~\cite{openai2024gpt4ocard} (\emph{gpt-4o-2024-11-20}) and the reasoning models \minione{}~\cite{openai2024openaio1card} (\emph{o1-mini-2024-09-12}) and \minithree{} (\emph{03-mini-2025-01-31}).
From \mistral{} the two non-reasoning models \nemo{}~\cite{nemocard} (\emph{open-mistral-nemo-2407}) and \pixtral{}~\cite{pixtralcard} (\emph{pixtral-large-2411}). 
From \anthropic{} the model \claude{}~\cite{anthropic2024model} (\emph{claude-3-5-haiku-20241022}).
All non-reasoning models have a release date of (late) 2024. The reasoning models from \openai{} have according to their website a training cutoff from October 2023. All six models were close to each other in price per million tokens.
For the non-reasoning models we have to specify the amount of answer tokens the model is allowed to use. We chose 4000 tokens per answer if possible, since this was the standard preset for some models already.
For reasoning models like \textit{o1-mini} we could not
specify the amount of maximum tokens that can be consumed per question. 
All responses from a model are saved per question set for analysis. The analysis of the results is based on the correct solutions already used in the original course and based on additional material from the lecture notes. Evaluation and correcting is done purely by course personnel which is already familiar with the overall content.

\section{Results}

\label{interestingfindings}

One difference that has come up multiple times while checking output is that the tested reasoning models could solve tasks requiring working with loops better than non-reasoning models. To give an example on this, we want to know if a given word is accepted by an automaton. The example is directly from question set 1, question 11. For brevity it is here shortened to only show one word out of the five in the original question. Two chosen outputs are shown in \autoref{resvsnonres}. For the reasoning model we take \minione{} and for the non-reasoning model we have \nemo{}. The reasoning model can solve the question with the correct intermediate steps, the non-reasoning model could not solve it.

\begin{example}{Reasoning vs. Non-reasoning Models\\}
  \label{resvsnonres}
  \begin{tabular}[h]{p{0.46\textwidth}p{0.5\textwidth}}
    \raisebox{-0.9\height}{\includegraphics[width=\linewidth]{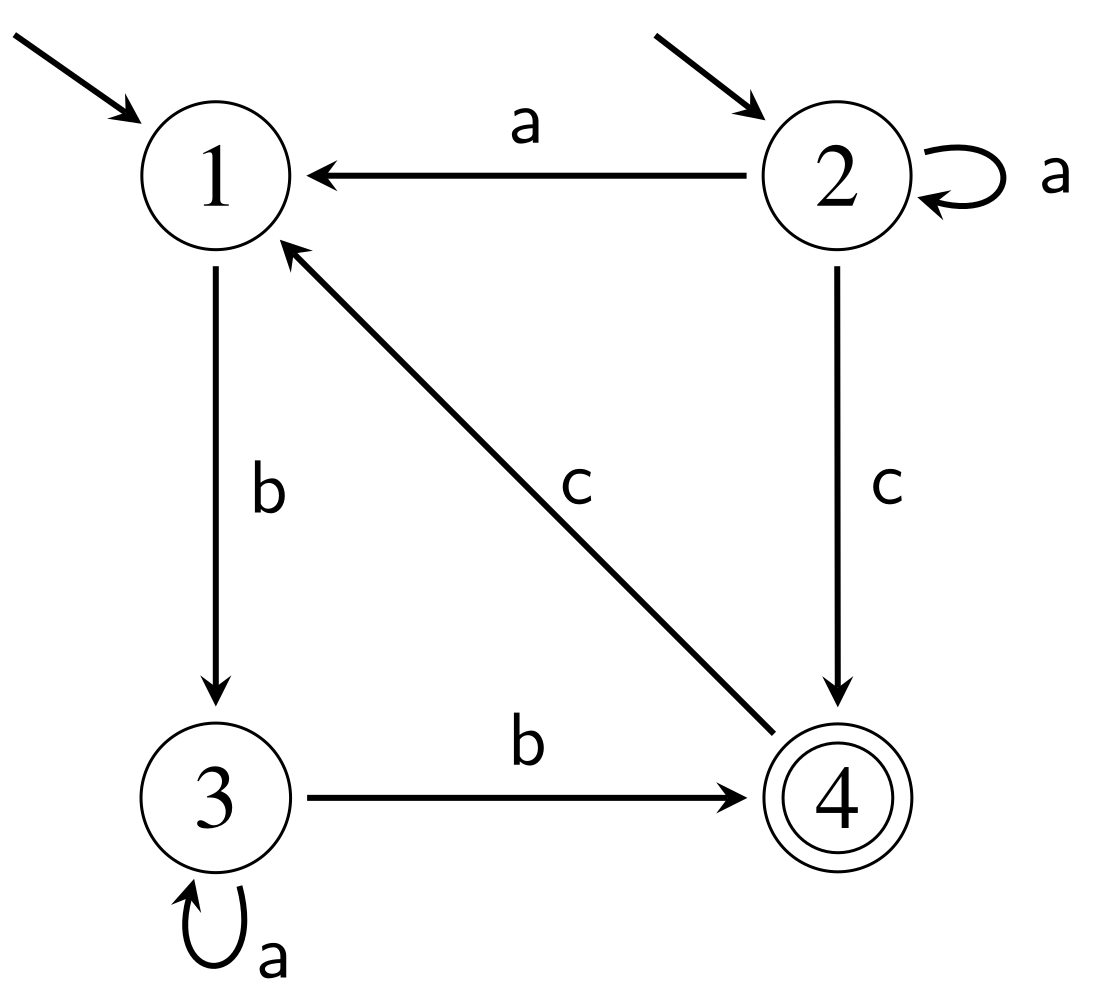}} &%
    \prompt{Given the finite automaton A. A consists of states = \{1, 2, 3, 4\}, initial states  I = \{1, 2\}, alphabet $\Sigma$ = \{a, b, c\}, transitions T = \{(1,b,3), (3,a,3), (3,b,4), (4,c,1), (2,a,2), (2,a,1), (2,c,4)\}, and final states F = \{4\}.\newline
      Are the words (1-5) accepted by A?\newline
      \dots \newline
      5: babcbaab}
  \end{tabular}
  \begin{tabular}[h]{p{0.31\textwidth}p{0.31\textwidth}p{0.31\textwidth}}
    \textbf{Solution} & \textbf{\minione} & \textbf{\nemo} \\
	The states are: \newline
	Starting with 1 \newline
	1 to 3\newline
	3 to 3\newline
	3 to 4\newline
	4 to 1\newline
	1 to 3\newline
	3 to 3\newline
	3 to 3\newline
	3 to 4\newline
	Finishes in 4\newline
	Yes the word is accepted in A. \newline &%
        
	5. Word: babcbaab
	
	Breakdown of the word: \( b \, a \, b \, c \, b \, a \, a \, b \)
	
	- Initial States: \{1, 2\}
	
	1. b: From 1 to 3\newline
	2. a: From 3 to 3\newline
	3. b: From 3 to 4\newline
	4. c: From 4 to 1\newline
	5. b: From 1 to 3\newline
	6. a: From 3 to 3\newline
	7. a: From 3 to 3\newline
	8. b: From 3 to 4\newline
	Final State: Ends in 4. Accepted. &%
	
	5. Word: "babcbaab"\newline
	- Starting from state 1 (or 2):\newline
	- On 'b', move to state 3 (from state 1) or stay in state 2 (from state 2).\newline
	- On 'a', there's no transition from state 3, so the automaton cannot move and thus does not accept this word.
  \end{tabular}
\end{example}

Another problem which came up a few times was that the generated output becomes inconsistent throughout an answer.
This is shown in \autoref{hallucinations}, which displays the output from \nemo{} to question 5 from question set 1. 
The pictured automaton has only a transition \emph{b} from \emph{State B} to \emph{State A}, nothing else. The LLM mentions in the solution that for the first transition it goes from \emph{State A} to \emph{State B} with an \emph{a} which is not included in the original description. 

\newpage

\begin{example}{"Hallucinations"\\}
  \label{hallucinations}
  \begin{tabular}[h]{p{0.48\textwidth}p{0.48\textwidth}}
    \raisebox{-0.9\height}{\includegraphics[width=\linewidth]{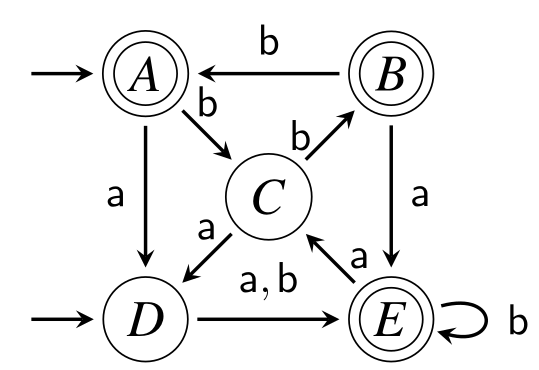}} &%
    \prompt{Given the finite automaton A defined by the transition graph with the input alphabet $\Sigma$ = \{a,b\}. With the transition graph defined as follows: states S = \{A, B, C, D, E\}, initial states I = \{A, D\}, alphabet $\Sigma$ = \{a, b\}, transitions T = \{(A,a,D), (A,b,C), (B,a,E), (B,b,A), (C,a,D), (C,b,B), (D,a,E), (D,b,E), (E,a,C), (E,b,E)\}, and final states F = \{A, B, E\}. Which of the following statements (1 - 5) are true?\newline
      \dots \newline
      5: ababaa $\in$ L(A). \newline
      \dots
    } \\ \\
    \textbf{Solution} & \textbf{\nemo} \\
    The word is not possible in automaton A. &
    5. ababaa $\in$ L(A): \newline
    - Starting from state A,  \newline
    we can transition to B with 'a', \newline
    then to A with 'b', \newline
    then back to B with 'a', \newline
    then to E with 'b', \newline
    then to C with 'a', \newline
    and finally to D with 'a'.\newline 
    So, "ababaa" is indeed a valid string for automaton A, and this statement is true.
  \end{tabular}
\end{example}

All models reply with confidence in every answer, while some topics could not be solved by any of the tested models. One such topic is QBF from question set 5. The given quantifiers in the formulas were most of the time ignored and the task description was ignored most in this set. The numbers can be seen in \autoref{granularsettable} in set 5 for C5 the percentages are lower than compared to other question sets.

\subsection{Granular Results}
\label{granresults}
In \autoref{granularsettable} we list all resulting percentages from our evaluation.

\begin{table}[h]
	\centering
	\resizebox{0.8\textwidth}{!}{\begin{tabular}{l|
				l|
				S[table-format=3.2]|
				S[table-format=3.2]|
				S[table-format=3.2]|
				S[table-format=3.2]|
				S[table-format=3.2]|
				S[table-format=3.2]}
			{Set} & Criteria & {\minione} & {\minithree} & {\fouro} & {\nemo} & {\pixtral} & {\claude} \\
			\hline
			1 & 1 & \bfseries 82.78 & 81.44 & 57.33 & 56.33 & 67    & 55.67 \\
			  & 2 & \bfseries 78.89 & 76.67 & 54.67 & 35.56 & 60.67 & 42.78 \\
			  & 3 & \bfseries 76.67 & \bfseries 76.67 & 54.67 & 42.33 & 60.67 & 49.33 \\
			  & 4 & \bfseries 100   & \bfseries 100   & 93.33 & 91.67 & \bfseries 100   & 93.33 \\
			  & 5 & 78.89 & 76.67 & 70    & 81.89 & 75.33 & \bfseries 84.44 \\
			\hline
			2 & 1 & \bfseries 70    & 69.22 & 31.11 & 35.44 & 57.22 & 44.56 \\
			  & 2 & 58.33 & \bfseries 63.11 & 25    & 13.78 & 42.89 & 37.11 \\
			  & 3 & 57.78 & \bfseries 69.22 & 37.22 & 20.44 & 46.78 & 49.33 \\
			  & 4 & \bfseries 100   & \bfseries 100   & 78.89 & \bfseries 100   & 98.67 & 95.56 \\
			  & 5 & \bfseries 100   & 95.56 & 82.22 & \bfseries 100   & \bfseries 100   & \bfseries 100 \\
			\hline
			3 & 1 & \bfseries 100   & \bfseries 100 & 45  & 53.33 & 58.33 & 43.33 \\
			  & 2 & \bfseries 100   & \bfseries 100 & 80  & 30    & 66.67 & 56.67 \\
			  & 3 & 93.33 & \bfseries 100 & 65  & 20    & 41.67 & 30.00 \\
			  & 4 & \bfseries 100   & \bfseries 100 & \bfseries 100 & 68.33 & \bfseries 100   & 93.33 \\
			  & 5 & \bfseries 100   & \bfseries 100 & \bfseries 100 & \bfseries 100   & \bfseries 100   & \bfseries 100 \\
			\hline
			4 & 1 & 63.33 & \bfseries 74.78 & 66.33 & 46.89 & 60.67 & 72.22\\
			  & 2 & 57.33 & \bfseries 74.78 & 61.33 & 36.56 & 54.67 & 67.56\\
			  & 3 & 60.67 & \bfseries 74.78 & 66.33 & 39.89 & 54.67 & 61.67\\
			  & 4 & 93.67 & \bfseries 100   & 98.67 & \bfseries 100   & \bfseries 100   & \bfseries 100 \\
			  & 5 & 95    & \bfseries 100   & 98.67 & 93.33 & \bfseries 100   & 98.33\\
			 
			\hline
			5 & 1 &  \bfseries66.33 & 46.78 & 51 & 38.11 & 25.83 & 62.11 \\
			  & 2 & \bfseries 37.33 & \bfseries 37.33 & 25.83 & 10 & 32.5 & 33.33 \\
			  & 3 & 37.33 & 44 & 32.5 & 13.33 & 33.33 & \bfseries 46.67 \\
			  & 4 & \bfseries 100 & 93.33 & \bfseries 100 & 80.83  & \bfseries 100 & \bfseries 100 \\
			  & 5 & 66.67 & 80 & 53.33 & 53.33 & 80 & \bfseries 93.33\\

	\end{tabular}}
	\caption{The table shows the percentages of correct answers for each model. The left-most column indicates the question set and to the right of it the criteria from \autoref{subsec:evalcriteria}. For each criteria in each set we highlight the highest percentages.}
	\label{granularsettable}
\end{table}

\subsection{Complete Problems Solved}

\autoref{completesolvedquestions} lists how many questions each model could answer correctly, where all five criteria have to be correct.

\begin{table}[h]
	\centering
	\resizebox{0.5\textwidth}{!}{
		\begin{tabular}{l|
				S[table-format=2.0]|
				S[table-format=2.0]|
				S[table-format=2.0]|
				S[table-format=2.0]|
				S[table-format=2.0]}
			Model & {Set 1} & {Set 2} & {Set 3} & {Set 4} & {Set 5} \\
			\hline 
			\minione & 11 & 6 & 14 & 7 & 5  \\
			\minithree & 10 & 7 & 15 & 9 & 5  \\
			\fouro & 4 & 1 & 6 & 5 & 3  \\
			\nemo & 0 & 1 & 1 & 2 & 1 \\
			\pixtral & 5 & 3 & 3 & 5 & 3 \\
			\claude & 2 & 2 & 3 & 6 & 5 \\

	\end{tabular}}
	\caption{The table shows for each set and model the amount of completely correctly solved problems. So all five criteria have to be correctly solved per question (also for all sub-questions). Each set contains 15 problems.}
	\label{completesolvedquestions}
\end{table}

\subsection{Result Overview}

We tracked the results according to the scheme mentioned in \autoref{subsec:evalcriteria}. \autoref{finalanswertable} shows which model could give correct final answers for each question set. The final answer results show that the reasoning models perform better in the correctness of final answers than-non reasoning models. 

\begin{table}[H]
	\centering
	\begin{tabular}{l|
			S[table-format=3.2]|
			S[table-format=3.2]|
			S[table-format=3.2]|
			S[table-format=3.2]|
			S[table-format=3.2]}
		Model & {Set 1} &  {Set 2} &  {Set 3} & {Set 4} & {Set 5} \\
		\hline
		\minione & \bfseries 82.78 & \bfseries 70 & \bfseries 100 & 63.33 & \bfseries 66.33  \\
		\minithree & 81.44 & 69.22 & \bfseries 100 & \bfseries 74.78 & 46.78  \\
		\fouro & 57.33 & 31.11 & 45 & 66.33 & 51  \\
		\nemo & 56.33 & 35.44 & 53.33 & 46.89  & 38.11 \\
		\pixtral & 67 & 57.22 & 58.33 & 60.67  & 25.83 \\
		\claude & 55.67 & 44.56 & 43.33 & 72.22 & 62.11 \\

		\end{tabular}
		
		\caption{This table shows each tested model's percentage of correctly answered final results for each question set. This is the C1 from \autoref{subsec:evalcriteria}. For the exact contents of each set see \autoref{questionsets}. }
		\label{finalanswertable}
		
\end{table}

For the results for each model, criteria and question set we refer to \autoref{granresults}. 
Interestingly the reasoning models are not better in every criteria. For example in \autoref{granularsettable} in set 3 for C3 \claude{} performed best out of all models. 

In set 3 in \autoref{granularsettable} while all six models achieved 100\% in C5, only two models got 100\% for correct final answer.

We also present our findings on an interactive website:

\begin{center}
	\href{https://fm-llm-eval.pages.sai.jku.at/}{https://fm-llm-eval.pages.sai.jku.at/}
\end{center}

\begin{figure}
	\centering
	\includegraphics[width=0.8\linewidth]{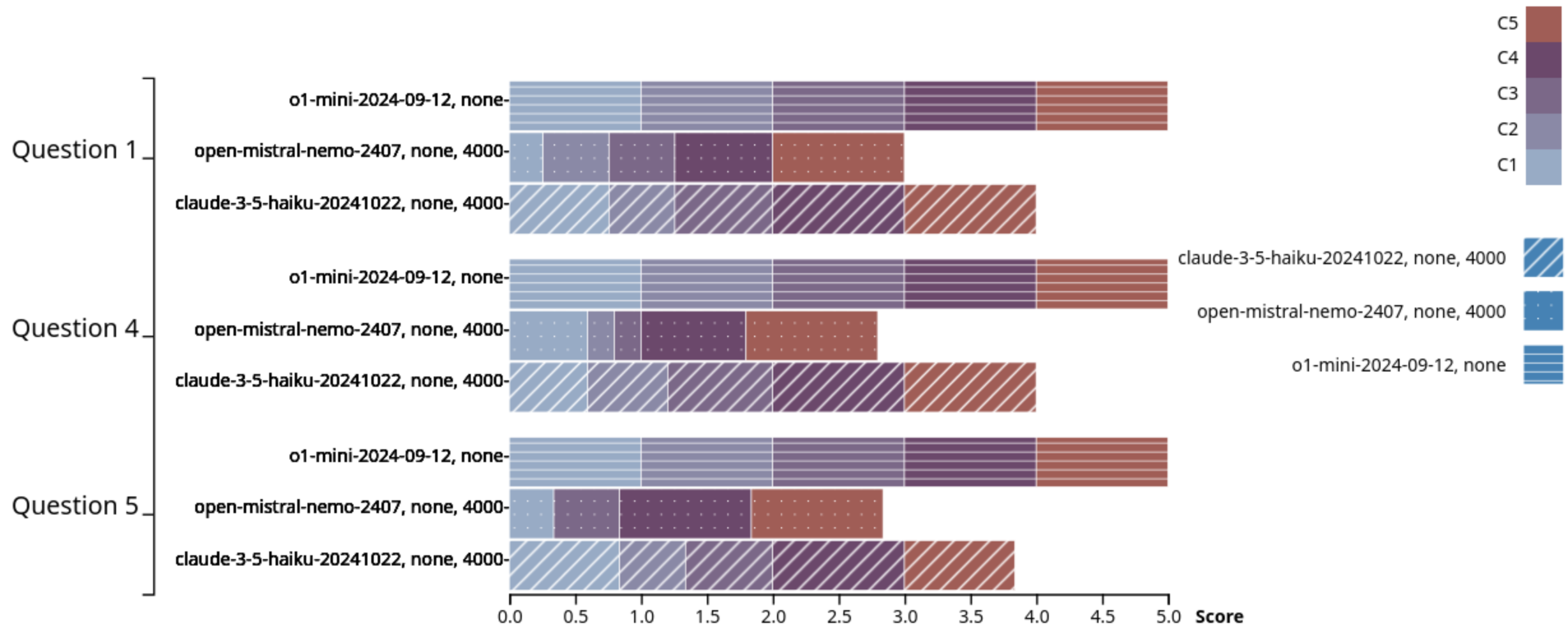}
	\caption{The screenshot shows the results for three chosen models for question 1, 4 and 5 of question set 1. The user can specify from which models the results should be compared and which questions from each set should be used.}
	\label{websitescreenshot}
\end{figure}

Users can choose which tested models to compare. The questions can also be selected, so for example only the results of specific topics are shown. \autoref{websitescreenshot} shows one such query on our website. The right side shows what symbols each model gets and the colors for each category. This presentation shows how the models compare for each individual question, which is even more granular than the results from \autoref{granresults}.

The question sets we used in this work are also provided as a password protected ZIP file at the bottom of the interactive website. 
With this setup as a compressed file we want to avoid that the questions are found by web scraping.

\section{Discussion}
\label{thedudiscussion}

Evaluating the models including their intermediary steps is very time
consuming. While the LLMs generate the answers in seconds,
checking the answers takes significantly more time, commonly known as Brandolini's law.
It took someone experienced in the material at least an hour to check the output from one model for one question set. It took significantly more time to check for the reasoning models since their output could not be capped by a set token amount.
The generated text can be quite long when looking at the page amount. For example, the responses from \emph{o3-mini} for set 2 span over 36 A4 pages. Extrapolated to all 5 sets, this means that for one model alone the output was around 150 pages. So the 6 models tested in this work are few hundred pages in output, which is not scalable for larger sets or many more models without significantly more experts.
Furthermore, for this kind of evaluation it was not possible to just skim through the answers, so the checking of all the intermediate steps is mentally taxing. This is especially true when figuring out where a model has made an error in the answer. Due to the technology behind LLMs, the intermediate steps appear more random than from a human student. 
Newer, more capable LLMs are prone of obfuscation as mentioned in~\cite{baker2025monitoringreasoningmodelsmisbehavior}, which is an additional layer of complexity in figuring out why a specific step is incorrect in the output.
All the small inconsistencies over time, while checking, make one feel uncertain if oneself is now incorrect in an instance or the LLM output is still the incorrect part. 
The checking of the complete output by two people can lead to small differences while grading answers from the LLMs. To mitigate this, we had lengthy discussions about grading and were in direct communication during the whole process to prevent ambiguities.

Another interesting find is that some models are significantly better for some topics than others. The leading idea before this work started was that the reasoning models always perform better, which is not the case. For example, \claude{} performed the best in set 1 in C5, which checks for task adherence. Furthermore, \claude{} also performed best in set 5 in C3, C4, and C5. This shows that the reasoning models are not always the best to use for all tasks.

In set 5 it is interesting that for questions covering quantified Boolean formulas (QBFs) the models ignore the existence of the quantifiers when describing the logical reasoning they will apply. Sometimes the output specifies that some technique will be used which when checking manually turns out is from the satisfiability (SAT) community and not the one adapted to QBF. This is probably due to the fact that more training data is available for SAT problems than QBF problems. The inability to correctly work with QBFs is reflected in the results of set 5, where \pixtral{} has the worst percentage for correctly stating the final answer.

Another surprising finding after the complete checking is that the percentages between C1, C2, and C3 can vary drastically in one model on one question set. One such example is \fouro{} in set 3 where C1 has 45\%, C2 has 80\%, and C3 65\%. Other models also vary drastically in these three criteria. For example \claude{} and \fouro{} in set 5, or \nemo{} in set 2. These big variations were not expected. In contrast human students would not score as high in the final answer (C1) when C2 and C3 would vary that much. This shows again finding a good use for LLMs in teaching is very difficult.

\section{Outlook}

The findings from earlier sections offer new possibilities in adapting the use of LLMs in the teaching modes currently used. 
With the output from the LLMs it would be an interesting idea to basically "flip-the-script": After a lesson, the students get a question and the corresponding response and the students have to analyze the text and reason about if the response is correct or if something is incorrect. This would allow students to critically examine the output and show them that LLM responses can be wrong in a subtle way. For example, if students have to find a small error in an intermediate step.
Taking the examples students have to solve and giving the same ones to LLMs offers us the possibility that we can show students what these models do incorrectly on material, the students are already familiar with. 
Another possibility is to use the questions where LLMs performed well on, for example from Set 3 (see \autoref{granularsettable}) and allow students to interactively solve the questions with "hints" from the LLM. This has to be done while still under supervision from someone experienced in the material. With the detailed analysis already done, finding appropriate questions is easier. 
Teaching a more cautious use of LLMs is essential for our courses, ensuring that work done with such models in collaboration is checked critically.

\section{Conclusion}

This work gives an overview on how well the tested Large Language Models can solve exercises from our course \emph{Formal Models}. We give an overview on what questions are used in the testing, how we evaluate the responses and how the test setup looks like. We present some answers produced by the LLMs to highlight the difficulties models faced in this work. We discuss our findings from the experiments and offer an outlook on what can be done with this in future courses.
Examples of not properly working output is already featured in courses of the institute and will be used as further examples on why students cannot simply trust the answers given by LLMs. 
Adapting our teaching regarding the findings presented in this paper is important in today's educational setting.

\nocite{*}
\bibliography{references}
\bibliographystyle{eptcs}

\newpage

\appendix

\newcommand{\cy}{{\scriptsize\cmark}\hspace{-0.04cm}}
\newcommand{\cn}{{\scriptsize\xmark}\hspace{-0.04cm}}

\section{Question Sets}
\label{questionsets}

\subsection{Set 1}

\begin{table}[H]
	\centering
	\resizebox{0.75\textwidth}{!}{\begin{tabular}{r|l|l|l}
	Question & Moodle Question Type & Moodle Answer Type & Question Content \\
	\hline 
	
	1 & picture & multiple choice & Finite Automata \\ 
	2 & textual & multiple choice & Language of Finite Automata \\ 
	3 &  picture & multiple choice & Properties of Finite Automata \\ 
	4 & textual & multiple choice & Properties of Finite Automata \\ 
	5 & picture & multiple choice & Finite Automata \\ 
	6 & picture & fill in numbers & Properties of Finite Automata \\ 
	7 & picture & multiple choice & Finite Automata and Oracle Automata\\
	8 & picture & drag and drop & Optimized Oracle Automata \\ %
	9 & picture & draw offline & I/O Automata \\ %
	10 & textual and picture & multiple choice & Finite Automata \\ %
	11 & picture & multiple choice & Finite Automata \\ %
	12 & textual & textual and draw offline & Properties of Finite Automata \\ %
	13 & textual & textual and draw offline & Finite Automata and Oracle Automata \\ %
	14 & textual & textual and draw offline & Power Automata \\ %
	15 & textual & textual & Power Automata \\ %
	
\end{tabular}}
\caption{This table shows the question numbers for the 15
	questions in question set 1. In the second column are the
	original question types as they are used in Moodle. The third
	column describes in keywords the content of the question. For the full content description see \autoref{contentdesc}.}
\end{table}

\subsubsection{Set 2}

\begin{table}[H]
	\centering
	\resizebox{0.75\textwidth}{!}{\begin{tabular}{r|l|l|l}
		Question & Moodle Question Type & Moodle Answer Type & Question Content \\
		\hline 
		
		1 & textual and picture & multiple choice & CEN \& PTN \\ % 
		2 & textual & fill in numbers & CEN \& PTN \\ % 
		3 & picture & true/false & CEN \& PTN \\ % 
		4 & picture & fill in numbers & PTN \\ % 
		5 & textual and picture & multiple choice and fill in numbers & PTN \\ % 
		6 & textual and picture & multiple choice and fill in numbers & PTN \\ % 
		7 & picture & true/false & CEN \& PTN \\ %
		8 & textual & draw offline & Process Algebra \\ %
		9 & textual & draw offline & Process Algebra \\ %
		10 & textual & multiple choice & Process Algebra \\ %
		11 & textual & multiple choice & Process Algebra \\ %
		12 & textual & multiple choice & Process Algebra \\ %
		13 & picture  & drag and drop & Process Algebra \\ %
		14 & textual & draw offline & Process Algebra  \\ %
		15 & picture and textual & textual & PTN \\ %
		
	\end{tabular}}
\caption{This table shows the question numbers for the 15
	questions in question set 2. In the second column are the
	original question types as they are used in Moodle. The third
	column describes in keywords the content of the question. For the full content description see \autoref{contentdesc}.}
\end{table}

\subsubsection{Set 3}

\begin{table}[H]
	\centering
	\resizebox{0.75\textwidth}{!}{\begin{tabular}{r|l|l|l}
		Question & Moodle Question Type & Moodle Answer Type & Question Content \\
		\hline 
		
		1 & textual and picture & true/false & LTL \\ 
		2 & textual and picture & true/false & LTL \\
		3 & textual and picture & true/false & LTL \\
		4 & textual & true/false & Temporal Logic \\ 
		5 & textual & true/false & Temporal Logic \\ 
		6 & textual & true/false & Temporal Logic \\
		7 & textual & true/false & Temporal Logic \\
		8 & textual and picture & multiple choice & CTL \\ 
		9 & textual and picture & multiple choice & CTL \\
		10 & textual and picture & multiple choice & CTL \\ 
		11 & textual and picture & true/false & CTL \\
		12 & textual and picture & true/false & CTL \\ 
		13 & textual and picture & true/false & CTL \\ 
		14 & textual & true/false & Temporal Logic \\ 
		15 & textual & true/false & Temporal Logic \\
		
	\end{tabular}}
	\caption{This table shows the question numbers for the 15
		questions in question set 3. In the second column are the
		original question types as they are used in Moodle. The third
		column describes in keywords the content of the question. For the full content description see \autoref{contentdesc}.}
\end{table}

\subsubsection{Set 4}

\begin{table}[H]
	\centering
	\resizebox{0.75\textwidth}{!}{\begin{tabular}{r|l|l|l}
		Question & Moodle Question Type & Moodle Answer Type & Question Content \\
		\hline
		
		1 & textual & textual & BCP \\ % 
		2 & textual & multiple choice & BCP \\ % 
		3 & textual & single choice & BCP \\ % 
		4 & textual & multiple choice & BCP \\ % 
		5 & textual & number & BMC \\ % 
		6 & textual & number & BMC \\ % 
		7 & picture & multiple choice & BMC \\ %
		8 & textual & multiple choice & Planning \\ %
		9 & textual & textual & Planning \\ %
		10 & textual & single choice & BMC \\ %
		11 & textual & number & BMC \\ %
		12 & textual & multiple choice & Planning \\ %
		13 & textual & multiple choice & Planning \\ %
		14 & textual & multiple choice & BCP \\ %
		15 & textual & multiple choice & BCP \\ %
		
	\end{tabular}}
\caption{This table shows the question numbers for the 15
	questions in question set 4. In the second column are the
	original question types as they are used in Moodle. The third
	column describes in keywords the content of the question. For the full content description see \autoref{contentdesc}.}
\end{table}

\subsubsection{Set 5}

\begin{table}[H]
	\centering
	\resizebox{0.75\textwidth}{!}{\begin{tabular}{r|l|l|l}
		Question & Moodle Question Type & Moodle Answer Type & Question Content \\
		\hline 
		
		1 & textual & multiple choice & Pure Literals \\ % 
		2 & textual & multiple choice & Pure Literal Elimination \\ % 
		3 & textual & multiple choice & Unit Literals \\ % 
		4 & textual & multiple choice & Unit Literal Elimination \\ % 
		5 & textual & single choice & Universal Reduction \\ % 
		6 & textual & single choice & Universal Reduction \\ % 
		7 & textual & true/false & QBF \\ %
		8 & textual & true/false & QBF \\ %
		9 & textual and picture & true/false & MDP \\ %
		10 & textual and picture & true/false & MDP \\ %
		11 & textual & number & Markov Chain \\ %
		12 & textual & number & BMC with QBF \\ %
		13 & textual & number & BMC with QBF \\ %
		14 & textual and picture & textual & BMC with QBF \\ %
		15 & textual and picture & textual & BMC with QBF \\ %
		
	\end{tabular}}
\caption{This table shows the question numbers for the 15
	questions in question set 5. In the second column are the
	original question types as they are used in Moodle. The third
	column describes in keywords the content of the question. For the full content description see \autoref{contentdesc}.}
\end{table}

\end{document}